\documentclass[11pt]{article}

\usepackage[preprint]{acl}

\usepackage{times}
\usepackage{latexsym}
\usepackage[T1]{fontenc}
\usepackage[utf8]{inputenc}
\usepackage{microtype}
\usepackage{inconsolata}
\usepackage[final]{graphicx}
\usepackage{amsmath,amssymb}
\usepackage{booktabs}
\usepackage{array}
\usepackage{tabularx}
\usepackage{pifont}
\usepackage{enumitem}
\usepackage{placeins}

\newcolumntype{Y}{>{\raggedright\arraybackslash}X}
\newcolumntype{C}{>{\centering\arraybackslash}X}

\title{Benchmarking LLM Trading Agents on Multimodal Financial Data}

\author{
  Jianing Hou\textsuperscript{1,2,3}\qquad
  Yuting Song\textsuperscript{4}\qquad
  Kun Gao\textsuperscript{3}\\[3pt]
  {\normalfont\normalsize \textsuperscript{1}School of Economics and Management, Tsinghua University}\\
  {\normalfont\normalsize \textsuperscript{2}Ateve lab\qquad \textsuperscript{3}Zhongguancun Academy}\\
  {\normalfont\normalsize \textsuperscript{4}Institute of High Performance Computing (IHPC),}\\
  {\normalfont\normalsize Agency for Science, Technology and Research (A*STAR)}
}
\hypersetup{pdfauthor={Jianing Hou, Yuting Song, Kun Gao}}

\begin{document}
\maketitle

\begin{abstract}
We replay month-end trades for seven U.S. stocks from 2021 to 2025. Does the same type of report help a single analyst and a team? We compare adding a report to an analyst's price and volume history with retaining the specialist's inputs in a team that reads several reports. Across eight models and ten report types, the two protocols agree on the direction of the change in annualized portfolio return for 37 of 80 pairs (46.25\%). Independently pairing the signs at their observed frequencies would give 45.31\% agreement. For Claude, adding an earnings transcript report changes 106 of 413 actions. Of these switches, 42 improve the five-day return on the position. In a separate comparison with identical reports, the team earns a higher annualized return than the single agent for all ten models. On the same holding schedule, 20-day momentum outperforms all 11 trading configurations before costs. Three validators recover the team's hidden action by majority vote in 69.78\% of decisions.
\end{abstract}

\section{Introduction}

Large language model (LLM) trading agents can assign a filing and a price chart to separate analysts, then debate whether to trade \citep{tradingagents,finagent,quantagents}. Portfolio returns alone say little about which report helped. An earnings call might explain a price move to an analyst who sees only prices and trading volume. Does the same type of report help a team that has already read the filing?

We distinguish \emph{evidence}, the source records or derived views supplied for a decision, from a \emph{report}, an analyst's interpretation of that evidence. We first compare report types across two settings that differ in both the other evidence available and the decision maker. We then give the same saved reports to a single agent and to a team. This second comparison measures how changing the decision workflow affects returns while holding its inputs fixed.

We make three contributions.
\begin{itemize}[leftmargin=*,nosep,label=$\bullet$]
\item We document eight source categories for seven U.S. firms from 2015 to 2025 and trace what each analyst receives. For example, the transcript analyst reads call excerpts, while the audio analyst receives recording metadata.
\item We pair trading actions for the same stock and month across report conditions. For Claude, the transcript comparison includes 27 direct switches between Buy and Sell for the single Market Analyst. Every switch in the team comparison involves Hold. On identical frozen reports, the team earns higher returns than the single agent for all ten models.
\item We benchmark 11 configurations of the trading system against long-only and momentum rules on the same five-day holding schedule. Momentum exceeds all 11 configurations in gross return. We also test whether three validators recover the team's final action from the analyst reports and written discussion.
\end{itemize}

\begin{figure*}[t]
\centering
\includegraphics[width=\textwidth]{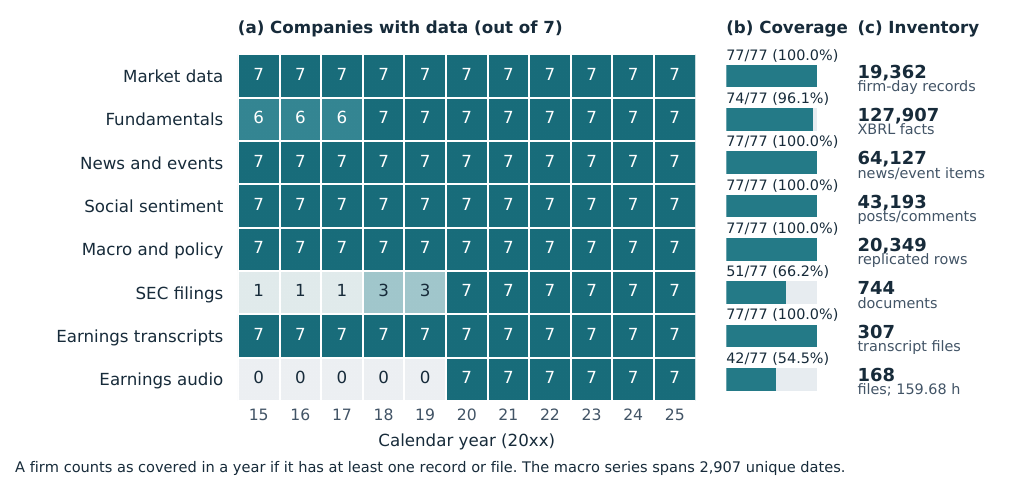}
\caption{\textbf{Inventory across seven firms and 11 years.} Cells count firms with at least one valid record or file in each year. The macro interface replicates 2,907 unique date rows across seven firms.}
\label{fig:dataset_coverage}
\end{figure*}

\section{Related Work}
\label{sec:related_work}

\subsection{Trading Agents and Benchmarks}

TradingAgents separates market analysis from investment and risk debates \citep{tradingagents}. Other agents combine multimodal inputs or price-derived signals \citep{finagent,mountainlion,quantagent}, simulate trading and coordination \citep{stockagent,quantagents,hedgeagents,contesttrade}, or draw on memory and reflection across trades \citep{finmem,tradinggpt,cryptotrade}. We adopt the analyst and decision roles of TradingAgents and vary which reports reach the decision maker. Saving the reports also lets us compare a single agent and a team on the same inputs.

StockBench scores sequences of daily trades informed by prices, fundamentals, and news \citep{stockbench}. Other benchmarks assess portfolio decisions \citep{ama,investorbench}, financial reasoning \citep{finben,marketbench}, live trading \citep{deepfund,aitrader,livetradebench}, or reliance on memorized future prices \citep{lookaheadbench}. We pair decisions by stock and month-end date. Across inputs and workflows, we use a common evidence cutoff, the same Buy/Hold/Sell choices, and the same five subsequent trading days for scoring.

\subsection{Financial Evidence and Decisions}

Multimodal benchmarks test how models read financial materials \citep{multifinben,cfbenchmarkmm,visfineval,finmme,mmefinance}, including charts \citep{chartvqa,mmcbenchmark}, documents \citep{finmmdocr,fintagging}, and earnings calls \citep{mimic,finaudio}. Related tasks assess the reasoning behind advice \citep{finerva} and the evidence for a claim \citep{financialvqa,finfact}.

A report can change an action from Buy to Hold. We pair actions across report conditions and compare the returns earned by the resulting positions. To ask whether another model can recover the action, we hide it and give validators the analyst reports and team discussion. Two readers can choose Buy for the same reason even if the report misquotes a revenue figure. Establishing whether the source supports that figure requires comparing the claim with the original filing.

\section{Dataset Construction}
\label{sec:dataset_construction}

\paragraph{Scope and units.}
The collection covers seven firms (Alphabet, Amazon, Apple, Broadcom, Microsoft, NVIDIA, and Tesla) across 11 calendar years, 2015--2025. Figure~\ref{fig:dataset_coverage} shows coverage by source and year. Our October 2026 inventory audit counts a source--firm--year cell as covered if it contains at least one data row. For filings, transcripts, and audio, we also check that the indexed file exists and is non-empty. Of the $8\times7\times11=616$ cells, 552 meet these criteria (89.6\%).

\begin{figure*}[t]
\centering
\includegraphics[width=\textwidth]{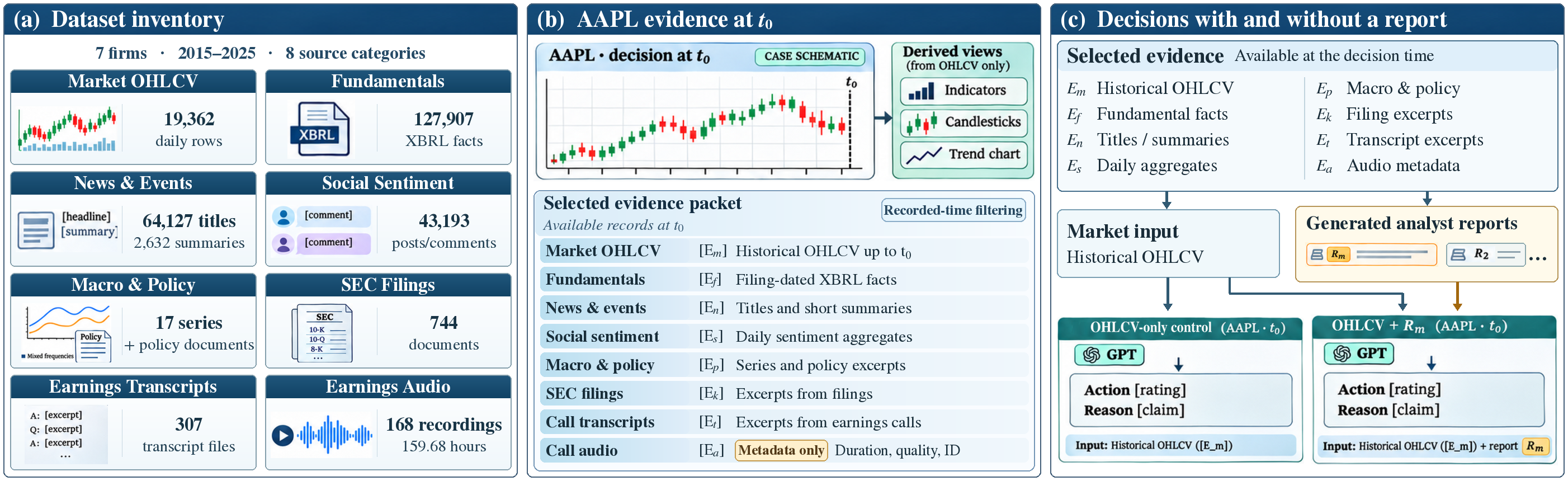}
\caption{\textbf{From source records to an AAPL trading decision.} (a) Inventory of eight source categories across seven firms. (b) An illustrative AAPL evidence packet at decision time $t_0$, including indicators and charts derived from price and volume. (c) The Market Analyst explains its decision from open, high, low, and close prices and trading volume (OHLCV-only), or from the same history plus one specialist report.}
\label{fig:agent_workflow}
\end{figure*}

\paragraph{Sources and provenance.}
Wharton Research Data Services (WRDS) supplies market records \citep{wrds_source}. The U.S. Securities and Exchange Commission (SEC) provides eXtensible Business Reporting Language (XBRL) Company Facts and filings through Electronic Data Gathering, Analysis, and Retrieval (EDGAR) \citep{sec_source}. Filings comprise 551 8-Ks, 146 10-Qs, and 47 10-Ks. We use 1,995 headlines from \texttt{m-ric/financial-news-2024} \citep{roucher2025headlines}, revision \texttt{0c7d6b4} (July 2025). Other news sources are Alpha Vantage, FNSPID \citep{fnspid}, two Yahoo Finance collections, and SEC event records. Hacker News sampling is capped at 100 items per keyword--quarter, reached in 427 windows. Lexicon labels yield 2,704 daily aggregates. Macro context uses Federal Reserve Economic Data (FRED) \citep{fred_source} and Federal Open Market Committee (FOMC) documents \citep{fomc_source}.

Transcripts comprise 279 public-dataset files, 19 Alpha Vantage files, and nine automatic speech recognition (ASR) outputs without diarization. Really Simple Syndication (RSS) enclosures supply recordings from 2020--2025. We exclude one mislabeled non-earnings event. Indexes retain provenance and quality flags, including file paths and hashes where available. We index transcripts and recordings separately at the file level.

\paragraph{Inventory coverage.}
Of the 64 empty partitions, 35 belong to audio, 26 to filings, and three to Broadcom fundamentals. Each of the eight categories has records for every firm and year from 2020 to 2025 (336/336 partitions). Appendix~\ref{app:dataset_details} gives the firm-level breakdown.

\paragraph{Evidence available per decision.}
Of 64,127 stored news titles, 2,632 have summaries (4.1\%). We inspected the archived Claude analyst prompts after date filtering and input truncation. Of 420 stock-months, 418 (99.5\%) include a headline and 58 (13.8\%) include a non-empty summary. Table~\ref{tab:source_modalities} in Appendix~\ref{app:dataset_details} reports availability and input counts for each source.

\section{Trading Agent Framework}
\label{sec:reference_agent}

\paragraph{Evidence and reports.}
For stock $i$ and decision time $t$, let $H_{i,t}$ be the latest 120 observations of open, high, low, and close prices and trading volume (OHLCV). The evidence set $\mathcal E_{i,t}$ contains the selected records, their sources, recorded times, and quality flags. Each analyst $m$ produces a report
\begin{equation}
R^{(m)}_{i,t}=g^{(m)}_\theta\bigl(T_m(H_{i,t},\mathcal E_{i,t});\xi_m\bigr),
\end{equation}
where $T_m$ selects or derives the input, $\theta$ specifies the model--service configuration, and $\xi_m$ denotes generation randomness. The decision maker takes the reports and its configured shared state as input. Figure~\ref{fig:agent_workflow} illustrates how an analyst report enters an AAPL trading decision.

\begin{figure*}[t]
\centering
\includegraphics[width=\textwidth]{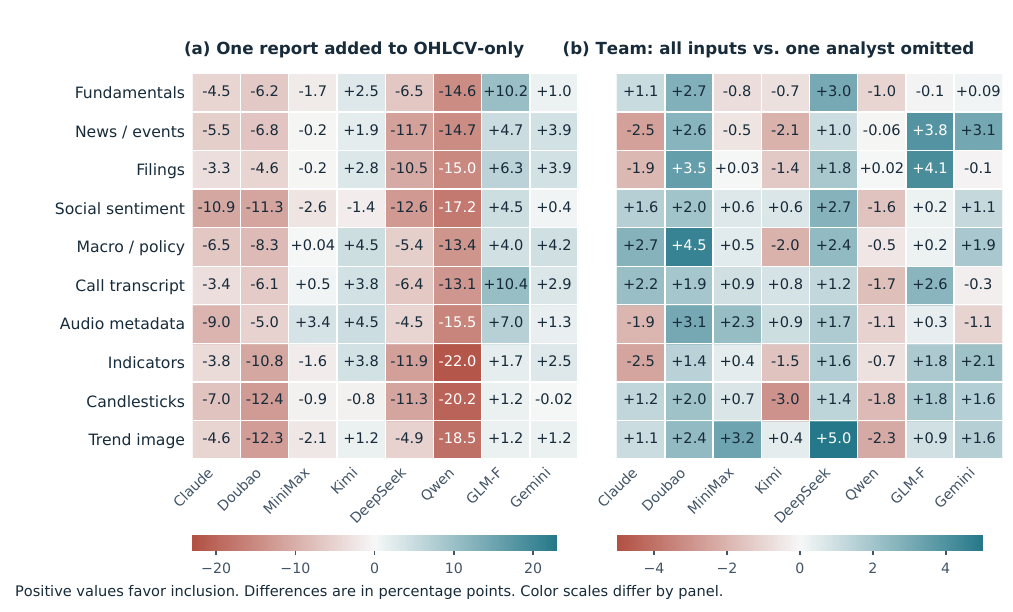}
\caption{\textbf{Changes in portfolio compound annual growth rate (CAGR), in percentage points (pp).} (a) The Market Analyst's CAGR with one report added to 120 daily bars minus its OHLCV-only CAGR. (b) The eight-role team's CAGR with all 12 inputs minus its CAGR after removing one analyst's report, score, and dedicated state. Positive values favor inclusion. Color scales differ by panel. Audio denotes recording metadata.}
\label{fig:ablation_heatmaps}
\end{figure*}

\paragraph{Agent organization.}
Inspired by TradingAgents and QuantHarness \citep{tradingagents,quantagent}, 12 first-layer AI analysts cover nine context roles and three quantitative/visual roles. Context roles are Market, external technical factors, fundamentals, news, filings, social, macro/policy, transcripts, and audio metadata. The other roles analyze indicators, candlesticks, and trends. External factors have no source data. The audio analyst summarizes availability, duration, and quality.

The trading system combines these 12 analysts with an eight-role decision team. The team consists of a Bull Researcher, a Bear Researcher, a Research Manager, a Trader, three Risk Analysts, and a Portfolio Manager. It conducts one round of investment debate and one round of risk debate. The Portfolio Manager's rating determines exposure. When the rating conflicts with the stated action, the system retains the output, flags the conflict, and trades on the rating.

\newpage
\section{Experimental Setup}
\label{sec:experimental_setup}

\paragraph{Episodes and timing.}
The historical replay covers seven stocks over 2021--2025. We use AAPL, AMZN, AVGO, GOOGL, MSFT, NVDA, and TSLA as dataset labels. The Alphabet return series is WRDS GOOG. Each stock contributes 60 month-end signals, giving 420 decisions per configuration. The seven December 2025 signals lack a complete holding window, leaving 413 eligible windows. We filter each source by its recorded dates or timestamps through the end of the month's last trading day in UTC. All conditions share this cutoff. Scoring uses the next five close-to-close returns, starting at the decision-day close. The trading system uses a 120-bar market window, bounded source context, and 40-day candlestick and 50-day trend charts when vision is enabled. Table~\ref{tab:experiment_context_bounds} lists the input bounds.

\paragraph{Configurations.}
We run the trading system with 11 model configurations, yielding 4,620 signals, 4,543 complete return windows, and 2,250 non-flat trades in those windows. Ten configurations accept images. The primary report ablations use Claude, Doubao, MiniMax, Kimi, DeepSeek, Qwen, GLM-Flash, and Gemini. Appendix~\ref{app:experimental_details} gives their generation settings and the separate GPT-Astra ablation.

\paragraph{Report additions and deletions.}
In the OHLCV-only control, a single Market Analyst reads the stock's last 120 daily OHLCV bars and chooses Buy, Hold, or Sell. Ten variants add one specialist report each. The no-data control, for external factors without source data, reuses the OHLCV-only action, as do cases with an unavailable report. The eight models yield 40,320 episode--condition records.

The full team uses all 12 analysts' inputs. Each deletion removes one analyst's report, score, and dedicated state. We keep the other analysts' reports fixed and rerun all eight downstream decision roles (40,320 decisions). For the ten report types shared with the addition experiment, the two protocols use separately generated reports (Figure~\ref{fig:ablation_heatmaps}).

\paragraph{Frozen-report comparison.}
Within each model and episode, we fix the market history, missingness indicators, and saved analyst reports. Conditions A and B use a single agent, and C and D use the eight-role team. A and C receive the saved Market Analyst's report, while B and D receive all reports. All four conditions use the shared market history.

\paragraph{No-intervention comparison.}
We rerun condition D three times per model with the same frozen reports and team settings. For each rerun, we subtract the CAGR of the original D run in the four-condition experiment (Table~\ref{tab:frozen_conditions}).

\paragraph{Screening downstream decisions.}
We sample the same 105 stock-months per trading configuration, with three month-ends per stock per year. We withhold the recorded final action and ask three validators (\texttt{glm-5.3}, \texttt{qwen3.5-122b-a10b}, and \texttt{gpt-6.2-sol}) to read the analyst reports and team discussion independently and choose Buy, Hold, or Sell. Our screen for potential downstream hallucinations flags a decision when fewer than two validators reproduce the team's action.

\paragraph{Execution and portfolio.}
Buy/Overweight, Hold, and Underweight/Sell map to exposures of $+1$, $0$, and $-1$. We hold each position for five daily returns and stay flat between windows. With daily stock exposure $q_{i,d}$ and asset return $r_{i,d}$, the gross portfolio return is
\begin{equation}
r_d^{\mathrm{port}}=\frac{1}{7}\sum_{i=1}^{7}q_{i,d}r_{i,d}.
\end{equation}
We compound daily portfolio returns across all 1,255 trading days, including flat days. The gross comparison uses zero transaction costs. Appendix~\ref{app:transaction_costs} applies one-way costs of 5, 10, and 20 basis points (1 bp = 0.01 percentage points) to the same positions.

\paragraph{Trading rules.}
Window long buys every stock in each five-day window and serves as the long-only comparison on the agents' schedule. Momentum takes the sign of each stock's 20-trading-day close-to-close return at month-end. Reversal takes the opposite position. The first signal, on January 29, 2021, uses the December 30, 2020 close as its starting price. Both rules trade all 413 eligible stock-months. The continuously invested equal-weight portfolio starts each trading day with one-seventh in each stock.

\paragraph{Metrics and uncertainty.}
The compound annual growth rate (CAGR) converts portfolio growth over the full replay to a constant annual rate using 252 trading days per year. We also report the annualized Sharpe ratio (zero risk-free rate, sample standard deviation), signed maximum drawdown (MDD), and win rate. A win is a positive five-day return among non-flat trades with complete windows. For $T$ daily portfolio returns and wealth $V_d$ with $V_0=1$,
\begin{align}
\mathrm{CAGR}&=\left[\prod_{d=1}^{T}(1+r_d^{\mathrm{port}})\right]^{252/T}-1,\\
\mathrm{Sharpe}&=\sqrt{252}\,
\frac{\operatorname{mean}(r_d^{\mathrm{port}})}
{\operatorname{std}(r_d^{\mathrm{port}})},\\
\mathrm{MDD}&=\min_d\left[\frac{V_d}{\max_{0\le s\le d}V_s}-1\right].
\end{align}
For each model and report type, the addition contrast subtracts OHLCV-only CAGR from CAGR with the added report. The retention contrast is the full team's CAGR minus its CAGR with one analyst's inputs removed. Both differences are in percentage points (pp), and positive values favor inclusion.

For each ablation contrast, we resample calendar months 2,000 times (seed 20261008), drawing the same months for the variant and its control and holding the generated decisions fixed. The 95\% interval uses the 2.5th and 97.5th percentiles of the resulting CAGR differences. Intervals are unadjusted for multiple comparisons or for selecting each model's highest-CAGR variant on the same months.

\section{Results and Analysis}
\label{sec:experimental_results}

\subsection{Trading Performance}
\label{subsec:full_results}

In the historical replay, three of the 11 trading configurations outperform the window-long rule (3.56\% CAGR). Gemini has the highest CAGR among the trading models (4.65\%), followed by Claude (4.58\%) and GLM-Flash (4.09\%). Momentum earns 6.73\% under the same holding schedule. Claude takes 169 non-flat trades, compared with 413 for momentum, and has both a higher Sharpe ratio (0.716 vs.\ 0.626) and a shallower maximum drawdown ($-8.75$\% vs.\ $-19.89$\%). Table~\ref{tab:full_pipeline_results} reports the continuously invested equal-weight portfolio separately.

At the stock level, all 11 configurations earn positive CAGR on TSLA and negative CAGR on AVGO. Only GPT-Astra is positive on AAPL (Tables~\ref{tab:stock_cagr_results} and~\ref{tab:stock_sharpe_results}).

Transaction costs change the ordering. At 20 bp per unit traded, Claude earns 2.57\%, momentum 1.78\%, and Gemini 0.94\%. Table~\ref{tab:net_cagr} in Appendix~\ref{app:transaction_costs} reports net CAGR at all four rates.

\begin{table}[t]
\centering
\small
\setlength{\tabcolsep}{2.2pt}
\begin{tabular}{@{}lrrrrr@{}}
\toprule
Strategy & CAGR & Sharpe & MDD & Trades & Win \\
\midrule
Gemini & 4.65 & 0.532 & -12.06 & 314 & 50.32 \\
Claude & 4.58 & 0.716 & -8.75 & 169 & 53.25 \\
GLM-Flash & 4.09 & 0.531 & -10.65 & 267 & 49.06 \\
DeepSeek & 2.35 & 0.319 & -10.36 & 214 & 47.20 \\
Kimi & 2.31 & 0.342 & -14.71 & 237 & 48.95 \\
GLM$^{\dagger}$ & 2.15 & 0.310 & -13.39 & 258 & 47.29 \\
GPT-Sol & 1.81 & 0.300 & -11.79 & 126 & 42.06 \\
Doubao & 1.13 & 0.172 & -14.16 & 176 & 43.18 \\
MiniMax & 0.03 & 0.041 & -14.50 & 157 & 46.50 \\
GPT-Astra & -0.05 & 0.043 & -15.99 & 175 & 43.43 \\
Qwen & -2.74 & -0.306 & -20.90 & 157 & 40.76 \\
\midrule
Window long & 3.56 & 0.316 & -24.00 & 413 & 55.21 \\
Momentum (20d) & 6.73 & 0.626 & -19.89 & 413 & 50.12 \\
Reversal (20d) & -7.52 & -0.626 & -37.64 & 413 & 47.70 \\
\midrule
Daily equal-weight & 33.29 & 1.103 & -42.94 & -- & -- \\
\bottomrule
\end{tabular}
\caption{Seven-stock portfolio performance at zero cost, 2021--2025. CAGR, signed maximum drawdown (MDD), and win rate are percentages. Trades count non-flat stock positions with complete five-day windows. The final row gives the continuously invested equal-weight portfolio. $^{\dagger}$ Vision disabled.}
\label{tab:full_pipeline_results}
\end{table}

The OHLCV-only Market Analyst earns a higher CAGR than the trading system for six of eight models (Table~\ref{tab:market_full}). DeepSeek earns 51.38\% in the OHLCV-only control and 2.35\% with the trading system, while Gemini earns 2.80\% and 4.65\%, respectively. This comparison changes both the information available and who makes the decision.

\begin{table}[t]
\centering
\small
\setlength{\tabcolsep}{4.5pt}
\begin{tabular}{lrrr}
\toprule
Model & OHLCV-only & Trading system & Diff. (pp) \\
\midrule
Claude & 31.90 & 4.58 & -27.32\\
Doubao & 13.41 & 1.13 & -12.28\\
MiniMax & -1.07 & 0.03 & +1.10\\
Kimi & 8.08 & 2.31 & -5.77\\
DeepSeek & 51.38 & 2.35 & -49.03\\
Qwen & 24.27 & -2.74 & -27.01\\
GLM-Flash & 24.51 & 4.09 & -20.42\\
Gemini & 2.80 & 4.65 & +1.85\\
\bottomrule
\end{tabular}
\caption{Gross CAGR (\%) for the OHLCV-only Market Analyst and the trading system with all 12 analysts. The difference is trading system minus OHLCV-only.}
\label{tab:market_full}
\end{table}

\begin{table}[tbp]
\centering
\small
\setlength{\tabcolsep}{3.1pt}
\begin{tabular}{@{}lrrr@{\hspace{9pt}}rrr@{}}
\toprule
& \multicolumn{3}{c}{Market Analyst} & \multicolumn{3}{c}{Decision team} \\
\cmidrule(lr){2-4}\cmidrule(l){5-7}
Without & Buy & Hold & Sell & Buy & Hold & Sell \\
\midrule
Buy  & 222 & 39 & 9  & 49 & 21  & 0  \\
Hold &   7 & 27 & 5  & 50 & 192 & 18 \\
Sell &  18 & 28 & 58 &  0 & 31  & 52 \\
\midrule
Changed  & \multicolumn{3}{c}{106 of 413} & \multicolumn{3}{c}{120 of 413} \\
Improved & \multicolumn{3}{c}{42 of 106}  & \multicolumn{3}{c}{69 of 120}  \\
\bottomrule
\end{tabular}
\caption{\textbf{Claude's actions with and without an earnings transcript report.} The workflows use separately generated reports for the same 413 complete stock-months. Rows give executed actions without the report, columns with it. Improved counts switches that raise the gross five-day return on the position.}
\label{tab:paired_actions}
\end{table}

\begin{table*}[t]
\centering
\footnotesize
\setlength{\tabcolsep}{2.6pt}
\begin{tabular}{@{}lrrrr@{\hspace{7pt}}rrrr@{\hspace{7pt}}rrrrr@{}}
\toprule
& \multicolumn{4}{c}{CAGR (\%)} & \multicolumn{4}{c}{Sharpe} & \multicolumn{5}{c}{CAGR contrast (pp)} \\
\cmidrule(lr){2-5}\cmidrule(lr){6-9}\cmidrule(lr){10-14}
Model & A & B & C & D & A & B & C & D & $B{-}A$ & $D{-}C$ & $C{-}A$ & $D{-}B$ & Inter. \\
\midrule
Claude & 6.48 & 2.96 & 8.14 & 4.73 & 0.882 & 0.421 & 1.143 & 0.742 & $-3.52$ & $-3.41$ & $+1.66$ & $+1.77$ & $+0.11$ \\
Doubao & 2.71 & $-0.48$ & 4.24 & 1.28 & 0.353 & $-0.032$ & 0.584 & 0.193 & $-3.19$ & $-2.96$ & $+1.53$ & $+1.76$ & $+0.23$ \\
MiniMax & 0.42 & $-0.58$ & 1.17 & 0.16 & 0.097 & $-0.048$ & 0.181 & 0.062 & $-1.00$ & $-1.01$ & $+0.75$ & $+0.74$ & $-0.01$ \\
Kimi & $-0.78$ & 1.36 & 0.84 & 2.64 & $-0.086$ & 0.214 & 0.153 & 0.381 & $+2.14$ & $+1.80$ & $+1.62$ & $+1.28$ & $-0.34$ \\
DeepSeek & 8.36 & 1.62 & 10.42 & 3.17 & 1.041 & 0.218 & 1.347 & 0.407 & $-6.74$ & $-7.25$ & $+2.06$ & $+1.55$ & $-0.51$ \\
Qwen & 1.63 & $-4.57$ & 3.46 & $-2.18$ & 0.216 & $-0.516$ & 0.437 & $-0.241$ & $-6.20$ & $-5.64$ & $+1.83$ & $+2.39$ & $+0.56$ \\
GLM-Flash & $-1.93$ & 2.75 & $-0.62$ & 4.36 & $-0.214$ & 0.368 & $-0.041$ & 0.576 & $+4.68$ & $+4.98$ & $+1.31$ & $+1.61$ & $+0.30$ \\
Gemini & $-0.36$ & 3.51 & 0.92 & 4.88 & $-0.026$ & 0.412 & 0.136 & 0.558 & $+3.87$ & $+3.96$ & $+1.28$ & $+1.37$ & $+0.09$ \\
GPT-Astra & 1.28 & $-1.42$ & 2.11 & 0.08 & 0.177 & $-0.143$ & 0.273 & 0.058 & $-2.70$ & $-2.03$ & $+0.83$ & $+1.50$ & $+0.67$ \\
GPT-Sol & 3.62 & 0.74 & 5.03 & 1.96 & 0.482 & 0.136 & 0.671 & 0.327 & $-2.88$ & $-3.07$ & $+1.41$ & $+1.22$ & $-0.19$ \\
\bottomrule
\end{tabular}
\caption{\textbf{Decision workflow and report set in the frozen-report experiment.} A and B use a single agent. C and D use the eight-role team. A and C receive the Market Analyst's report. B and D receive all 12 reports. All conditions share the same OHLCV history. The interaction is $(D-C)-(B-A)$.}
\label{tab:frozen_conditions}
\end{table*}

\subsection{Report Additions and Analyst Deletions}
\label{subsec:pair_results}

Across 80 additions, the mean change in CAGR is $-3.79$ pp, with 30 positive changes (Figure~\ref{fig:ablation_heatmaps}a). GLM-Flash gains from all ten additions, Gemini from nine, and Kimi from eight. Claude, Doubao, DeepSeek, and Qwen have no positive addition. The largest gain for GLM-Flash comes from a call transcript ($+10.39$ pp, 95\% interval $[2.71,18.56]$). The 95\% intervals exclude zero for two positive and 27 negative contrasts.

Among the 80 model--report pairs shared across experiments, deleting the analyst's input lowers team CAGR in 55 pairs and raises it in 25. Retaining the analyst's inputs raises CAGR by $0.79$ pp on average. Trend images have the largest mean retained contribution ($+1.52$ pp), followed by macro/policy reports ($+1.20$ pp) and transcripts ($+0.95$ pp). Across the full set of 96 deletions, eight intervals exclude zero. One is DeepSeek's external-factor role. Deleting its placeholder changes the prompt and state passed to the team. Tables~\ref{tab:selected_pair} and~\ref{tab:selected_loo} give model-specific intervals.

\paragraph{How often do the contrasts agree?}
The two CAGR changes have the same sign in 37 of 80 pairs (46.25\%). Given 30 positive additions and 55 positive retentions, independently pairing the two sets of signs would give $(30\times55+50\times25)/80^2\approx45.31\%$ agreement, 0.94 pp below the observed rate. This reference uses only the marginal counts. Across the signed changes, Pearson $r=0.113$ and Spearman $\rho=0.030$ (Figure~\ref{fig:cross_design}).

\paragraph{From a report to a different action.}
For Claude, the transcript report lowers the Market Analyst's CAGR from 31.90\% to 28.49\%. The most common switch is Buy to Hold (39 stock-months). In 18 others the analyst reverses from Sell to Buy (Table~\ref{tab:paired_actions}). Of 106 switches, 42 earn a higher five-day return and 64 earn a lower one. For the team, retaining the transcript analyst's inputs raises CAGR from 2.39\% to 4.58\%. All 120 team switches involve Hold, and 69 improve the five-day return.

The Market Analyst's switches span all seven stocks. Across the 59 complete holding months, the seven-stock portfolio earns less with the report in 29, more in 19, and the same in 11. The largest shortfall relative to the OHLCV-only control follows the July 2024 signal (+0.60\% versus +5.23\% over five days). Using the OHLCV-only actions for that month and keeping the transcript actions elsewhere raises CAGR to 29.66\%.

\paragraph{Holding the reports fixed.}
The frozen-report experiment crosses the decision workflow with the report set (Table~\ref{tab:frozen_conditions}). With the Market Analyst's report in both workflows, the team's CAGR exceeds the single agent's for all ten models, by 1.43 pp on average ($C-A$). With all 12 reports, the team leads for the same ten models, by 1.52 pp on average ($D-B$). Expanding the report set raises CAGR for Kimi, GLM-Flash, and Gemini in both workflows and lowers it for the other seven. The two changes ($B-A$ and $D-C$) track each other across models (Pearson $r=0.996$). Across three reruns per model, condition D differs from its original CAGR by at most 0.36 pp (Appendix~\ref{app:frozen_reports}).

\subsection{Can Validators Recover the Team's Decision?}
In 806 of 1,155 decisions (69.78\%), at least two validators recover the team's action from the written record. The other 349 decisions (30.22\%) fall below this threshold. All three validators recover the action in 448 cases, and none does so in 127. The flag rate ranges from 16/105 for Claude (15.2\%) to 43/105 for GLM with vision disabled (41.0\%). Appendix~\ref{app:decision_consistency} gives the results for each trading configuration.

\section{Discussion}
\label{sec:discussion}

\paragraph{Exposure changes how returns should be read.}
The 59 complete monthly windows cover 295 of 1,255 trading days (23.5\%). Window long invests on all 295 and earns 3.56\% CAGR. An agent that chooses Hold has less exposure. The continuously invested equal-weight portfolio earns 33.29\% CAGR over all 1,255 days. Within the five-day schedule, Claude trails momentum by 2.15 pp before costs and leads by 0.79 pp at a one-way cost of 20 bp.

\paragraph{What changes across the two protocols?}
The single analyst reads daily OHLCV bars with or without a report. The team retains the other reports and reruns eight decision roles after removing one analyst's report, score, and state. Thus the two protocols differ in background evidence, input format, and decision maker. The frozen-report experiment holds inputs fixed across workflows.

\section{Conclusion}

We added one specialist report to a single Market Analyst's price and volume history. For the team, we compared returns with and without the corresponding analyst's inputs. Across eight models and ten report types, changes in portfolio compound annual growth rate (CAGR) had the same sign in 37 of 80 comparisons (46.25\%), close to the 45.31\% expected from independently pairing the observed signs. In Claude's transcript comparison, only the single analyst switched directly between Buy and Sell. In a separate experiment with identical saved reports, the team earned higher CAGR than the single agent for all ten models under both report sets.

\section*{Limitations}

The replay covers seven large U.S. technology firms on a single five-day holding schedule. The stocks and models share the same market months, so a common price movement can affect many of the 80 model--report comparisons. The primary ablations use one set of generated decisions per condition, and the paired-month intervals hold those decisions fixed. The three reruns of condition D measure generation variability for the team with all reports frozen.

A model may have encountered later news or prices during training and may use that knowledge in a historical replay \citep{lookaheadbench}. We apply release lags to FRED observations, but the stored series use the latest revisions at collection time. A value supplied to an agent may therefore differ from the one investors saw on that date. The news collection contains headlines and short summaries, social inputs use capped keyword samples, and audio inputs describe the recordings. Source licenses govern redistribution.

Future work will check individual report claims against their source records, then edit a claim and trace whether the team repeats it, corrects it, or changes its action.

\bibliography{custom,revision_sources_20261027}

@article{stockagent,
  author = {Zhang, Chong and Liu, Xinyi and Zhang, Zhongmou and Jin, Mingyu and Li, Lingyao and Wang, Zhenting and Hua, Wenyue and Shu, Dong and Zhu, Suiyuan and Jin, Xiaobo and Li, Sujian and Du, Mengnan and Zhang, Yongfeng},
  title = {When {AI} Meets Finance ({StockAgent}): A Benchmark for Simulating Large Language Model Behaviors in Controlled Trading Environments},
  journal = {ACM Transactions on Intelligent Systems and Technology},
  year = {2026},
  articleno = {3844605},
  publisher = {Association for Computing Machinery},
  doi = {10.1145/3844605},
  url = {https://doi.org/10.1145/3844605}
}

@article{finmem,
  author  = {Yu, Yangyang and Li, Haohang and Chen, Zhi and Jiang, Yuechen and Li, Yang and Suchow, Jordan W. and Zhang, Denghui and Khashanah, Khaldoun},
  title   = {{FinMem}: A Performance-Enhanced {LLM} Trading Agent With Layered Memory and Character Design},
  journal = {IEEE Transactions on Big Data},
  year    = {2025},
  month   = {December},
  volume  = {11},
  number  = {6},
  pages   = {3443--3459},
  doi     = {10.1109/TBDATA.2025.3593370},
  url     = {https://doi.org/10.1109/TBDATA.2025.3593370}
}

@article{tradingagents,
  author  = {Xiao, Yijia and Sun, Edward and Luo, Di and Wang, Wei},
  title   = {{TradingAgents}: Multi-Agents {LLM} Financial Trading Framework},
  journal = {arXiv preprint arXiv:2412.20138v7},
  year    = {2025},
  doi     = {10.48550/arXiv.2412.20138},
  url     = {https://arxiv.org/abs/2412.20138v7}
}

@inproceedings{finagent,
  author    = {Zhang, Wentao and Zhao, Lingxuan and Xia, Haochong and Sun, Shuo and Sun, Jiaze and Qin, Molei and Li, Xinyi and Zhao, Yuqing and Zhao, Yilei and Cai, Xinyu and Zheng, Longtao and Wang, Xinrun and An, Bo},
  title     = {A Multimodal Foundation Agent for Financial Trading: Tool-Augmented, Diversified, and Generalist},
  booktitle = {Proceedings of the 30th ACM SIGKDD Conference on Knowledge Discovery and Data Mining},
  year      = {2024},
  pages     = {4314--4325},
  publisher = {Association for Computing Machinery},
  doi       = {10.1145/3637528.3671801},
  url       = {https://doi.org/10.1145/3637528.3671801}
}

@article{mountainlion,
  author  = {Wu, Siyi and
    Wang, Junqiao and
    Guan, Zhaoyang and
    Zhao, Leyi and
    Song, Xinyuan and
    Ying, Xinyu and
    Yu, Dexu and
    Wang, Jinhao and
    Zhang, Hanlin and
    Pak, Michele and
    He, Yangfan and
    Xin, Yi and
    Wang, Jianhui and
    Shi, Tianyu},
  title   = {{MountainLion}: A Multi-Modal {LLM}-Based Agent System for Interpretable and Adaptive Financial Trading},
  journal = {arXiv preprint arXiv:2507.20474v3},
  year    = {2025},
  doi     = {10.48550/arXiv.2507.20474},
  url     = {https://arxiv.org/abs/2507.20474v3}
}

@inproceedings{quantagents,
    title = "{QuantAgents}: Towards Multi-agent Financial System via Simulated Trading",
    author = "Li, Xiangyu  and
      Zeng, Yawen  and
      Xing, Xiaofen  and
      Xu, Jin  and
      Xu, Xiangmin",
    editor = "Christodoulopoulos, Christos  and
      Chakraborty, Tanmoy  and
      Rose, Carolyn  and
      Peng, Violet",
    booktitle = "Findings of the {A}ssociation for {C}omputational {L}inguistics: {EMNLP} 2025",
    month = nov,
    year = "2025",
    address = "Suzhou, China",
    publisher = "Association for Computational Linguistics",
    url = "https://aclanthology.org/2025.findings-emnlp.945/",
    doi = "10.18653/v1/2025.findings-emnlp.945",
    pages = "17438--17464",
    ISBN = "979-8-89176-335-7"
}

@inproceedings{hedgeagents,
  author = {Li, Xiangyu and Zeng, Yawen and Xing, Xiaofen and Xu, Jin and Xu, Xiangmin},
  title = {{HedgeAgents}: A Balanced-aware Multi-agent Financial Trading System},
  booktitle = {Companion Proceedings of the ACM on Web Conference 2025},
  year = {2025},
  pages = {296--305},
  publisher = {Association for Computing Machinery},
  doi = {10.1145/3701716.3715232},
  url = {https://doi.org/10.1145/3701716.3715232}
}

@article{contesttrade,
  author  = {Zhao, Li and
    Sun, Rui and
    Jiang, Zuoyou and
    Yang, Bo and
    Bai, Yuxiao and
    Chen, Mengting and
    Li, Jing and
    Bai, Zuo},
  title   = {{ContestTrade}: A Multi-Agent Trading System Based on Internal Contest Mechanism},
  journal = {arXiv preprint arXiv:2508.00554v5},
  year    = {2026},
  doi     = {10.48550/arXiv.2508.00554},
  url     = {https://arxiv.org/abs/2508.00554v5}
}

@article{finaudio,
  author  = {Cao, Yupeng and
    Li, Haohang and
    Yu, Yangyang and
    Javaji, Shashidhar Reddy and
    He, Yueru and
    Huang, Jimin and
    Xie, Qianqian and
    Dimino, Fabrizio and
    Liu, Xiao-yang and
    Subbalakshmi, K. P. and
    Qiu, Meikang and
    Ananiadou, Sophia and
    Nie, Jian-Yun},
  title   = {{FinAudio}: A Benchmark for Audio Large Language Models in Financial Applications},
  journal = {arXiv preprint arXiv:2503.20990v3},
  year    = {2025},
  doi     = {10.48550/arXiv.2503.20990},
  url     = {https://arxiv.org/abs/2503.20990v3}
}

@article{mimic,
  author  = {Ghosh, Sohom and Maji, Arnab and Naskar, Sudip Kumar},
  title   = {{MiMIC}: Multi-Modal {Indian} Earnings Calls Dataset to Predict Stock Prices},
  journal = {arXiv preprint arXiv:2504.09257},
  year    = {2025},
  month   = {April},
  doi     = {10.48550/arXiv.2504.09257},
  url     = {https://arxiv.org/abs/2504.09257}
}

@article{lookaheadbench,
  author  = {Benhenda, Mostapha},
  title   = {{Look-Ahead-Bench}: a Standardized Benchmark of Look-ahead Bias in Point-in-Time {LLM}s for Finance},
  journal = {arXiv preprint arXiv:2601.13770},
  year    = {2026},
  month   = {January},
  doi     = {10.48550/arXiv.2601.13770},
  url     = {https://arxiv.org/abs/2601.13770}
}

@inproceedings{ama,
  author = {Qian, Lingfei and Peng, Xueqing and Smith, Hanley and Han, Yi and He, Yueru and Li, Haohang and Cao, Yupeng and Yu, Yangyang and Xiong, Guojun and Lu, Peng and Wang, Yan and Zhang, Vincent Jim and He, Huan and Lopez-Lira, Alejandro and Huang, Jimin and Nie, Jian-Yun and Ananiadou, Sophia},
  title = {When Agents Trade: Live Multi-Market Trading Arena for {LLM} Agents},
  booktitle = {Proceedings of the ACM Web Conference 2026},
  year = {2026},
  pages = {7833--7844},
  publisher = {Association for Computing Machinery},
  doi = {10.1145/3774904.3792821},
  url = {https://dl.acm.org/doi/10.1145/3774904.3792821}
}

@article{stockbench,
  author  = {Chen, Yanxu and
    Yao, Zijun and
    Liu, Yantao and
    Xin, Amy and
    Ye, Jin and
    Yu, Jianing and
    Hou, Lei and
    Li, Juanzi},
  title   = {{StockBench}: Can {LLM} Agents Trade Stocks Profitably In Real-world Markets?},
  journal = {arXiv preprint arXiv:2510.02209v2},
  year    = {2026},
  doi     = {10.48550/arXiv.2510.02209},
  url     = {https://arxiv.org/abs/2510.02209v2}
}

@inproceedings{investorbench,
  author    = {Li, Haohang and Cao, Yupeng and Yu, Yangyang and Javaji, Shashidhar Reddy and Deng, Zhiyang and He, Yueru and Jiang, Yuechen and Zhu, Zining and Subbalakshmi, K.p. and Huang, Jimin and Qian, Lingfei and Peng, Xueqing and Suchow, Jordan W. and Xie, Qianqian},
  title     = {{INVESTORBENCH}: A Benchmark for Financial Decision-Making Tasks with {LLM}-based Agent},
  booktitle = {Proceedings of the 63rd Annual Meeting of the Association for Computational Linguistics (Volume 1: Long Papers)},
  year      = {2025},
  month     = {July},
  pages     = {2509--2525},
  address   = {Vienna, Austria},
  publisher = {Association for Computational Linguistics},
  doi       = {10.18653/v1/2025.acl-long.126},
  url       = {https://aclanthology.org/2025.acl-long.126/}
}

@article{finben,
  author  = {Xie, Qianqian and Han, Weiguang and Chen, Zhengyu and Xiang, Ruoyu and Zhang, Xiao and He, Yueru and Xiao, Mengxi and Li, Dong and Dai, Yongfu and Feng, Duanyu and Xu, Yijing and Kang, Haoqiang and Kuang, Ziyan and Yuan, Chenhan and Yang, Kailai and Luo, Zheheng and Zhang, Tianlin and Liu, Zhiwei and Xiong, Guojun and Deng, Zhiyang and Jiang, Yuechen and Yao, Zhiyuan and Li, Haohang and Yu, Yangyang and Hu, Gang and Huang, Jiajia and Liu, Xiao-Yang and Lopez-Lira, Alejandro and Wang, Benyou and Lai, Yanzhao and Wang, Hao and Peng, Min and Ananiadou, Sophia and Huang, Jimin},
  title   = {{FinBen}: A Holistic Financial Benchmark for Large Language Models},
  journal = {Advances in Neural Information Processing Systems},
  year    = {2024},
  volume  = {37},
  pages   = {95716--95743},
  doi     = {10.52202/079017-3033},
  url     = {https://proceedings.neurips.cc/paper_files/paper/2024/hash/adb1d9fa8be4576d28703b396b82ba1b-Abstract-Datasets_and_Benchmarks_Track.html}
}

@article{marketbench,
  author  = {Srivastava, Abhay and Jung, Sam and Mateega, Spencer},
  title   = {{Market-Bench}: Evaluating Large Language Models on Introductory Quantitative Trading and Market Dynamics},
  journal = {arXiv preprint arXiv:2512.12264v2},
  year    = {2026},
  doi     = {10.48550/arXiv.2512.12264},
  url     = {https://arxiv.org/abs/2512.12264v2}
}

@inproceedings{multifinben,
    title = "{MultiFinBen}: Benchmarking Large Language Models for Multilingual and Multimodal Financial Application",
    author = "Peng, Xueqing  and
      Qian, Lingfei  and
      Wang, Yan  and
      Xiang, Ruoyu  and
      He, Yueru  and
      Ren, Yang  and
      Jiang, Mingyang  and
      Zhang, Vincent Jim  and
      Guo, Yuqing  and
      Zhao, Jeff  and
      He, Huan  and
      Han, Yi  and
      Feng, Yun  and
      Jiang, Yuechen  and
      Cao, Yupeng  and
      Li, Haohang  and
      Yu, Yangyang  and
      Wang, Xiaoyu  and
      Gao, Penglei  and
      Lin, Shengyuan  and
      Wang, Keyi  and
      Yang, Shanshan  and
      Zhao, Yilun  and
      Liu, Zhiwei  and
      Lu, Peng  and
      Huang, Jerry  and
      Wang, Suyuchen  and
      Papadopoulos, Triantafillos  and
      Giannouris, Polydoros  and
      Soufleri, Efstathia  and
      Chen, Nuo  and
      Deng, Zhiyang  and
      Fu, Heming  and
      Zhao, Yijia  and
      Lin, Mingquan  and
      Qiu, Meikang  and
      Smith, Kaleb E  and
      Cohan, Arman  and
      Liu, Xiao-Yang  and
      Huang, Jimin  and
      Xiong, Guojun  and
      Lopez-Lira, Alejandro  and
      Chen, Xi  and
      Tsujii, Junichi  and
      Nie, Jian-Yun  and
      Ananiadou, Sophia  and
      Xie, Qianqian",
    editor = "Liakata, Maria  and
      Moreira, Viviane P.  and
      Zhang, Jiajun  and
      Jurgens, David",
    booktitle = "Proceedings of the 64th Annual Meeting of the {A}ssociation for {C}omputational {L}inguistics (Volume 1: Long Papers)",
    month = jul,
    year = "2026",
    address = "San Diego, California, United States",
    publisher = "Association for Computational Linguistics",
    url = "https://aclanthology.org/2026.acl-long.770/",
    doi = "10.18653/v1/2026.acl-long.770",
    pages = "16934--16963",
    ISBN = "979-8-89176-390-6"
}

@article{cfbenchmarkmm,
  author  = {Li, Jiangtong and Zhu, Yiyun and Cheng, Dawei and Ding, Zhijun and Jiang, Changjun},
  title   = {{CFBenchmark-MM}: {Chinese} Financial Assistant Benchmark for Multimodal Large Language Model},
  journal = {arXiv preprint arXiv:2506.13055},
  year    = {2025},
  month   = {June},
  doi     = {10.48550/arXiv.2506.13055},
  url     = {https://arxiv.org/abs/2506.13055}
}

@inproceedings{visfineval,
    title = "{VisFinEval}: A Scenario-Driven {C}hinese Multimodal Benchmark for Holistic Financial Understanding",
    author = "Liu, Zhaowei  and
      Guo, Xin  and
      Xia, Haotian  and
      Zeng, Lingfeng  and
      Lou, Fangqi  and
      Niu, Jinyi  and
      Li, Mengping  and
      Qi, Qi  and
      Li, Jiahuan  and
      Zhang, Wei  and
      Wang, Yinglong  and
      Cai, Weige  and
      Shen, Weining  and
      Zhang, Liwen",
    editor = "Christodoulopoulos, Christos  and
      Chakraborty, Tanmoy  and
      Rose, Carolyn  and
      Peng, Violet",
    booktitle = "Proceedings of the 2025 Conference on Empirical Methods in Natural Language Processing",
    month = nov,
    year = "2025",
    address = "Suzhou, China",
    publisher = "Association for Computational Linguistics",
    url = "https://aclanthology.org/2025.emnlp-main.1229/",
    doi = "10.18653/v1/2025.emnlp-main.1229",
    pages = "24088--24146",
    ISBN = "979-8-89176-332-6"
}

@inproceedings{finmme,
    title = "{FinMME}: Benchmark Dataset for Financial Multi-Modal Reasoning Evaluation",
    author = "Luo, Junyu  and
      Kou, Zhizhuo  and
      Yang, Liming  and
      Luo, Xiao  and
      Huang, Jinsheng  and
      Xiao, Zhiping  and
      Peng, Jingshu  and
      Liu, Chengzhong  and
      Ji, Jiaming  and
      Liu, Xuanzhe  and
      Han, Sirui  and
      Zhang, Ming  and
      Guo, Yike",
    editor = "Che, Wanxiang  and
      Nabende, Joyce  and
      Shutova, Ekaterina  and
      Pilehvar, Mohammad Taher",
    booktitle = "Proceedings of the 63rd Annual Meeting of the {A}ssociation for {C}omputational {L}inguistics (Volume 1: Long Papers)",
    month = jul,
    year = "2025",
    address = "Vienna, Austria",
    publisher = "Association for Computational Linguistics",
    url = "https://aclanthology.org/2025.acl-long.1426/",
    doi = "10.18653/v1/2025.acl-long.1426",
    pages = "29465--29489",
    ISBN = "979-8-89176-251-0"
}

@inproceedings{mmefinance,
  author = {Gan, Ziliang and Zhang, Dong and Li, Haohan and Wu, Yang and Lin, Xueyuan and Liu, Ji and Wu, Haipang and Fu, Chaoyou and Xu, Zenglin and Zhang, Rongjunchen and Dai, Yong},
  title = {{MME-Finance}: A Multimodal Finance Benchmark for Expert-level Understanding and Reasoning},
  booktitle = {Proceedings of the 33rd ACM International Conference on Multimedia},
  year = {2025},
  pages = {12867--12874},
  publisher = {Association for Computing Machinery},
  doi = {10.1145/3746027.3758230},
  url = {https://doi.org/10.1145/3746027.3758230}
}

@inproceedings{mmcbenchmark,
  author    = {Liu, Fuxiao and Wang, Xiaoyang and Yao, Wenlin and Chen, Jianshu and Song, Kaiqiang and Cho, Sangwoo and Yacoob, Yaser and Yu, Dong},
  title     = {{MMC}: Advancing Multimodal Chart Understanding with Large-scale Instruction Tuning},
  booktitle = {Proceedings of the 2024 Conference of the North American Chapter of the Association for Computational Linguistics: Human Language Technologies (Volume 1: Long Papers)},
  year      = {2024},
  pages     = {1287--1310},
  doi       = {10.18653/v1/2024.naacl-long.70},
  url       = {https://aclanthology.org/2024.naacl-long.70/}
}

@inproceedings{financialvqa,
  author    = {Raja, Sachin and Mondal, Ajoy and Jawahar, C. V.},
  title     = {{EviFiVQA}: A Benchmark for Evidence-Grounded Multi-hop Reasoning in Financial {VQA}},
  booktitle = {Document Analysis and Recognition -- ICDAR 2025},
  year      = {2025},
  pages     = {587--604},
  publisher = {Springer},
  doi       = {10.1007/978-3-032-04627-7\_34},
  url       = {https://link.springer.com/chapter/10.1007/978-3-032-04627-7_34}
}

@inproceedings{chartvqa,
    title = "{ChartQA}: A Benchmark for Question Answering about Charts with Visual and Logical Reasoning",
    author = "Masry, Ahmed  and
      Long, Do Xuan  and
      Tan, Jia Qing  and
      Joty, Shafiq  and
      Hoque, Enamul",
    editor = "Muresan, Smaranda  and
      Nakov, Preslav  and
      Villavicencio, Aline",
    booktitle = "Findings of the {A}ssociation for {C}omputational {L}inguistics: {ACL} 2022",
    month = may,
    year = "2022",
    address = "Dublin, Ireland",
    publisher = "Association for Computational Linguistics",
    url = "https://aclanthology.org/2022.findings-acl.177/",
    doi = "10.18653/v1/2022.findings-acl.177",
    pages = "2263--2279"
}

@article{finmmdocr,
    author = {Tang, Zichen and
      E, Haihong and
      Li, Rongjin and
      Liu, Jiacheng and
      Jia, Linwei and
      Hao, Zhuodi and
      Yang, Zhongjun and
      Li, Yuanze and
      Tian, Haolin and
      Hu, Xinyi and
      Zhao, Peizhi and
      Liu, Yuan and
      Wang, Zhengyu and
      Wang, Xianghe and
      Huang, Yiling and
      Lin, Xueyuan and
      Bai, Ruofei and
      Xie, Zijian and
      Huang, Qian and
      Cao, Ruining and
      Gao, Haocheng},
    title = {{FinMMDocR}: Benchmarking Financial Multimodal Reasoning with Scenario Awareness, Document Understanding, and Multi-Step Computation},
    journal = {Proceedings of the {AAAI} Conference on Artificial Intelligence},
    year = {2026},
    volume = {40},
    number = {30},
    pages = {25858--25866},
    publisher = {Association for the Advancement of Artificial Intelligence (AAAI)},
    doi = {10.1609/aaai.v40i30.39785},
    url = {https://ojs.aaai.org/index.php/AAAI/article/view/39785}
}

@article{fintagging,
  author  = {Wang, Yan and
    Qian, Lingfei and
    Peng, Xueqing and
    Ren, Yang and
    Wang, Keyi and
    Han, Yi and
    Feng, Dongji and
    Mo, Fengran and
    Lin, Shengyuan and
    Zhang, Qinchuan and
    He, Kaiwen and
    Luo, Chenri and
    Chen, Jianxing and
    Wu, Junwei and
    Xu, Chen and
    Xu, Ziyang and
    Huang, Jimin and
    Xiong, Guojun and
    Liu, Xiao-Yang and
    Xie, Qianqian and
    Nie, Jian-Yun},
  title   = {{FinTagging}: Benchmarking {LLMs} for Extracting and Structuring Financial Information},
  journal = {arXiv preprint arXiv:2505.20650v5},
  year    = {2026},
  doi     = {10.48550/arXiv.2505.20650},
  url     = {https://arxiv.org/abs/2505.20650v5}
}

@article{finerva,
  author  = {Chi, Jiarui},
  title   = {Interpretable Multimodal Reasoning for Robo-advisory: The {FinErva} Framework},
  journal = {Frontiers in Artificial Intelligence},
  year    = {2026},
  month   = {January},
  volume  = {8},
  pages   = {1752580},
  doi     = {10.3389/frai.2025.1752580},
  url     = {https://doi.org/10.3389/frai.2025.1752580}
}

@inproceedings{finfact,
  author    = {Rangapur, Aman and Wang, Haoran and Jian, Ling and Shu, Kai},
  title     = {{Fin-Fact}: A Benchmark Dataset for Multimodal Financial Fact-Checking and Explanation Generation},
  booktitle = {Companion Proceedings of the ACM on Web Conference 2025},
  year      = {2025},
  pages     = {785--788},
  address   = {Sydney NSW, Australia},
  publisher = {Association for Computing Machinery},
  doi       = {10.1145/3701716.3715292},
  url       = {https://doi.org/10.1145/3701716.3715292}
}

@article{tradinggpt,
  author  = {Li, Yang and Yu, Yangyang and Li, Haohang and Chen, Zhi and Khashanah, Khaldoun},
  title   = {{TradingGPT}: Multi-Agent System with Layered Memory and Distinct Characters for Enhanced Financial Trading Performance},
  journal = {arXiv preprint arXiv:2309.03736},
  year    = {2023},
  month   = {September},
  doi     = {10.48550/arXiv.2309.03736},
  url     = {https://arxiv.org/abs/2309.03736}
}

@inproceedings{deepfund,
 author = {Li, Changlun and Shi, Yao and Wang, Chen and Duan, Qiqi and Ruan, Runke and Huang, Weijie and Long, Haonan and Huang, Lijun and Tang, Nan and Luo, Yuyu},
 booktitle = {Advances in Neural Information Processing Systems},
 doi = {10.52202/085713-5554},
 editor = {D. Belgrave and C. Zhang and H. Lin and R. Pascanu and P. Koniusz and M. Ghassemi and N. Chen},
 publisher = {Curran Associates, Inc.},
 title = {Time Travel is Cheating: Going Live with {DeepFund} for Real-Time Fund Investment Benchmarking},
 url = {https://proceedings.neurips.cc/paper_files/paper/2025/hash/f37b0e09b90e9a6833aacf5768362b54-Abstract-Datasets_and_Benchmarks_Track.html},
 volume = {38},
 year = {2025}
}

@article{aitrader,
  author  = {Fan, Tianyu and Yang, Yuhao and Jiang, Yangqin
             and Zhang, Yifei and Chen, Yuxuan and Huang, Chao},
  title   = {{AI-Trader}: Benchmarking Autonomous Agents in Real-Time Financial Markets},
  journal = {arXiv preprint arXiv:2512.10971},
  year    = {2025},
  doi     = {10.48550/arXiv.2512.10971},
  url     = {https://arxiv.org/abs/2512.10971}
}

@article{livetradebench,
  author  = {Yu, Haofei and Li, Fenghai and You, Jiaxuan},
  title   = {{LiveTradeBench}: Seeking Real-World Alpha with Large Language Models},
  journal = {arXiv preprint arXiv:2511.03628},
  year    = {2025},
  doi     = {10.48550/arXiv.2511.03628},
  url     = {https://arxiv.org/abs/2511.03628}
}

@inproceedings{cryptotrade,
  author = {Li, Yuan and Luo, Bingqiao and Wang, Qian and Chen, Nuo and Liu, Xu and He, Bingsheng},
  title = {{CryptoTrade}: A Reflective {LLM}-based Agent to Guide Zero-shot Cryptocurrency Trading},
  booktitle = {Proceedings of the 2024 Conference on Empirical Methods in Natural Language Processing},
  year = {2024},
  pages = {1094--1106},
  publisher = {Association for Computational Linguistics},
  doi = {10.18653/v1/2024.emnlp-main.63},
  url = {https://aclanthology.org/2024.emnlp-main.63/}
}

@article{quantagent,
  author  = {Xiong, Fei and
    Zhang, Xiang and
    Feng, Aosong and
    Sun, Siqi and
    You, Chenyu},
  title   = {{QuantHarness}: Price-Driven Multi-Agent {LLMs} for High-Frequency Trading},
  journal = {arXiv preprint arXiv:2509.09995v4},
  year    = {2026},
  doi     = {10.48550/arXiv.2509.09995},
  url     = {https://arxiv.org/abs/2509.09995v4}
}

@misc{wrds_source,
  author = {{Wharton Research Data Services}},
  title = {{Wharton Research Data Services (WRDS)}},
  year = {2026},
  url = {https://wrds-www.wharton.upenn.edu/},
  note = {Online resource; accessed 27 October 2026}
}

@misc{sec_source,
  author = {{U.S. Securities and Exchange Commission}},
  title = {Accessing {EDGAR} Data},
  year = {2021},
  url = {https://www.sec.gov/search-filings/edgar-search-assistance/accessing-edgar-data},
  note = {Accessed 27 October 2026}
}

@misc{fred_source,
  author = {{Federal Reserve Bank of St. Louis}},
  title = {{FRED}: Federal Reserve Economic Data},
  year = {2026},
  url = {https://fred.stlouisfed.org/},
  note = {Online resource; accessed 27 October 2026}
}

@misc{fomc_source,
  author = {{Board of Governors of the Federal Reserve System}},
  title = {Federal Open Market Committee},
  year = {2026},
  url = {https://www.federalreserve.gov/monetarypolicy/fomc.htm},
  note = {Online resource; accessed 27 October 2026}
}

@inproceedings{fnspid,
    author = {Dong, Zihan and
      Fan, Xinyu and
      Peng, Zhiyuan},
    title = {{FNSPID}: A Comprehensive Financial News Dataset in Time Series},
    booktitle = {Proceedings of the 30th {ACM} {SIGKDD} Conference on Knowledge Discovery and Data Mining},
    year = {2024},
    pages = {4918--4927},
    publisher = {ACM},
    doi = {10.1145/3637528.3671629},
    url = {https://doi.org/10.1145/3637528.3671629}
}

@misc{roucher2025headlines,
  author = {Roucher, Aymeric},
  title = {{financial-news-2024}},
  year = {2025},
  howpublished = {Hugging Face},
  note = {Dataset revision \texttt{0c7d6b4}, July 3, 2025},
  url = {https://huggingface.co/datasets/m-ric/financial-news-2024/tree/0c7d6b41445c4d2747ca7d4029f4a446a763d01a}
}

\appendix
\section{Implementation and Additional Experimental Results}
\label{app:experimental_details}

\subsection{Identifiers and Generation Settings}

The trading configurations in Table~\ref{tab:experiment_configs} answer in Chinese with a suggested limit of 1,000 characters per response. In the GPT-Astra deletion experiment, we pair each decision with an all-reports decision for the same stock and month using the same gateway and temperature setting. Singularity uses a temperature of 0.7 and ALB uses the service default.

\begin{table*}[tbp]
\centering
\small
\setlength{\tabcolsep}{3.5pt}
\begin{tabularx}{\textwidth}{llcrrrY}
\toprule
& & & & \multicolumn{2}{c}{Max. output tokens} & \\
\cmidrule(lr){5-6}
Trading model & Model identifier & Gateway & Temp. & Trading & Addition & Report ablations\\
\midrule
Claude & \texttt{claude-opus-5-5} & ALB & -- & 16,384 & 8,192 & Primary.\\
Doubao & \texttt{doubao-seed-2-1-pro} & ALB & 0.7 & 16,384 & 8,192 & Primary.\\
MiniMax & \texttt{MiniMax-M3} & ALB & 0.7 & 16,384 & 8,192 & Primary.\\
Kimi & \texttt{kimi-k3} & ALB & 1.0 & 8,192 & 16,384 & Primary.\\
DeepSeek & \texttt{deepseek-flash} & ALB & 0.7 & 16,384 & 8,192 & Primary.\\
Qwen & \texttt{qwen3.8-max-0902} & ALB & 0.7 & 16,384 & 8,192 & Primary.\\
GLM-Flash & \texttt{glm-5.3-flash} & ALB & 0.7 & 16,384 & 16,384 & Primary.\\
Gemini & \texttt{gemini-3.8-flash} & ALB & 0.7 & 16,384 & 8,192 & Primary.\\
GPT-Astra & \texttt{gpt-6-astra} & Singularity & 0.7 & 2,400 & 2,400 & Separate comparison.\\
GPT-Sol & \texttt{gpt-5.6-sol} & Singularity & 0.7 & 2,400 & -- & --\\
GLM$^{\dagger}$ & \texttt{glm-5.3} & Singularity & 0.7 & 2,400 & -- & --\\
\bottomrule
\end{tabularx}
\caption{Trading model identifiers and generation settings. Limits apply per model call. Primary deletion runs use the trading limit. A dash under Temp. denotes the service default. $^{\dagger}$ Vision disabled. The decision validators are \texttt{glm-5.3}, \texttt{qwen3.5-122b-a10b}, and \texttt{gpt-6.2-sol}.}
\label{tab:experiment_configs}
\end{table*}

\subsection{Input Bounds and Missingness}

\begin{table*}[tbp]
\centering
\small
\begin{tabularx}{\textwidth}{p{2.5cm}p{3.4cm}p{3.2cm}Y}
\toprule
Source / view & Selection bound & Time field / provenance & Input details\\
\midrule
Market data & Latest 120 daily observations & Trading date & The trading system shows its Market Analyst the latest 10 bars.\\
Fundamentals & 1,095 days; at most 120 rows & \texttt{filed\_at} & Facts selected by filing date.\\
News/events & 180 days; at most 40 records & \texttt{published\_at\_utc} & Headline/short-text source; some reports unavailable.\\
Filings & 730 days; at most six documents & \texttt{accepted\_at\_utc} & Excerpts from the start and end of each long filing.\\
Social & 180 days; at most 80 rows & Daily aggregate date & Uses structured sentiment aggregates.\\
Macro/policy & 730 days / 365 days & Series/document date, release-lag rules & Latest-revised numerical values remain.\\
Call transcripts & Latest two calls & \texttt{earnings\_date} & Up to 12,000 characters per call excerpt.\\
Audio metadata & Latest four recordings & \texttt{call\_date\_utc} & Index/quality metadata, without acoustic input.\\
Indicators & Derived from the 120-bar history & Same market snapshot & Computed values and recent series.\\
Candlestick / trend & 40 / 50 trading days & Same market snapshot & Vision-dependent runtime images.\\
\bottomrule
\end{tabularx}
\caption{Source-specific context selection. The adapters select excerpts from the start and end of long documents. The default context-prompt limit is 30,000 characters.}
\label{tab:experiment_context_bounds}
\end{table*}

\begin{figure*}[tbp]
\centering
\includegraphics[width=\textwidth]{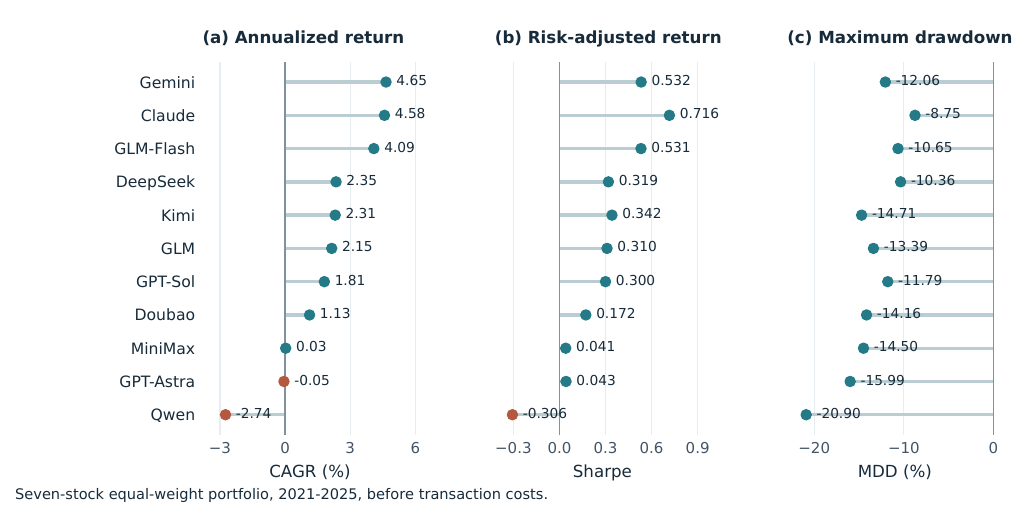}
\caption{\textbf{Portfolio return and risk by trading model.} Models are ordered by portfolio CAGR. A maximum drawdown closer to zero indicates a smaller loss from peak to trough.}
\label{fig:full_pipeline_performance}
\end{figure*}

\begin{figure*}[tbp]
\centering
\includegraphics[width=\textwidth]{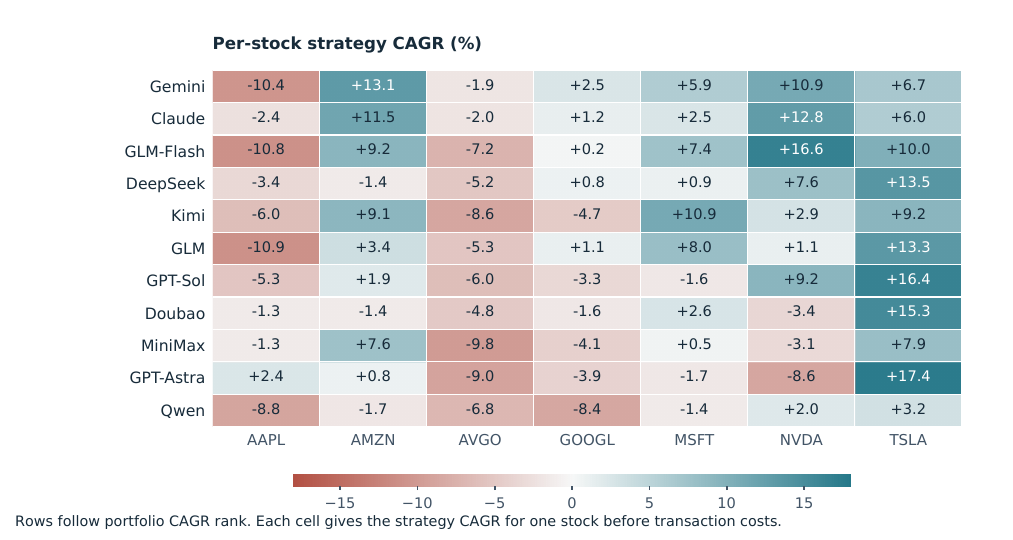}
\caption{\textbf{Trading returns by stock and model.} All 11 configurations earn positive CAGR on TSLA and negative CAGR on AVGO. Only GPT-Astra earns positive CAGR on AAPL. Table~\ref{tab:stock_cagr_results} gives the corresponding values.}
\label{fig:stock_heterogeneity}
\end{figure*}

Missing input produces a neutral report that marks the absence of data. The system records unsupported vision steps as unavailable. The report-addition experiment reuses the corresponding OHLCV-only decision when the auxiliary report is unavailable. The logs record refusals, empty outputs, truncation, retries, and model-identifier mismatches. Request fingerprints include prompts, settings, and image hashes.

\subsection{Portfolio and Stock-Level Results}

Figure~\ref{fig:full_pipeline_performance} compares portfolio returns, Sharpe ratios, and drawdowns across all 11 trading configurations.

The portfolio compounds the daily arithmetic mean of stock strategy returns. For example, Gemini's mean stock CAGR is 3.82\%, while its portfolio CAGR is 4.65\%; Claude's corresponding values are 4.22\% and 4.58\%.

\subsection{Detailed Per-Stock Annualized Returns}
\label{app:stock_performance}

Table~\ref{tab:stock_cagr_results} gives the 77 stock-level CAGRs underlying Figure~\ref{fig:stock_heterogeneity}. Models are ordered by portfolio CAGR as in Table~\ref{tab:full_pipeline_results}.

\begin{table*}[tbp]
\centering
\small
\setlength{\tabcolsep}{6pt}
\renewcommand{\arraystretch}{1.08}

\begin{tabular}{lrrrrrrrr}
\toprule
Model & AAPL & AMZN & AVGO & GOOGL & MSFT & NVDA & TSLA & Mean \\
\midrule
Gemini & -10.43 & \textbf{13.07} & \textbf{-1.88} & \textbf{2.48} & 5.91 & 10.91 & 6.65 & 3.82 \\
Claude & -2.40 & 11.46 & -1.99 & 1.21 & 2.45 & 12.75 & 6.03 & \textbf{4.22} \\
GLM-Flash & -10.83 & 9.19 & -7.22 & 0.20 & 7.40 & \textbf{16.56} & 10.02 & 3.62 \\
DeepSeek & -3.37 & -1.38 & -5.19 & 0.79 & 0.90 & 7.64 & 13.52 & 1.84 \\
Kimi & -6.05 & 9.10 & -8.58 & -4.68 & \textbf{10.89} & 2.88 & 9.17 & 1.82 \\
GLM$^\dagger$ & -10.88 & 3.42 & -5.31 & 1.08 & 7.99 & 1.07 & 13.28 & 1.52 \\
GPT-Sol & -5.32 & 1.93 & -6.05 & -3.28 & -1.57 & 9.20 & 16.39 & 1.61 \\
Doubao & -1.28 & -1.39 & -4.81 & -1.64 & 2.57 & -3.41 & 15.28 & 0.76 \\
MiniMax & -1.32 & 7.58 & -9.80 & -4.10 & 0.54 & -3.12 & 7.88 & -0.33 \\
GPT-Astra & \textbf{2.39} & 0.84 & -8.99 & -3.91 & -1.67 & -8.63 & \textbf{17.40} & -0.37 \\
Qwen & -8.81 & -1.74 & -6.84 & -8.45 & -1.38 & 2.03 & 3.21 & -3.14 \\

\bottomrule
\end{tabular}

\caption{\textbf{Annualized strategy return by stock (CAGR, \%).} Each strategy trades five-day windows at zero cost over 2021--2025. Mean averages the seven stock-level CAGRs. Bold marks the highest value in each column. $^{\dagger}$ Vision disabled.}

\label{tab:stock_cagr_results}
\end{table*}

\subsection{Detailed Per-Stock Sharpe Ratios}
\label{app:stock_sharpe}

Table~\ref{tab:stock_sharpe_results} uses each stock's full series of daily strategy returns, including days when the position is flat.

\begin{table*}[tbp]
\centering
\small
\setlength{\tabcolsep}{6pt}
\renewcommand{\arraystretch}{1.08}

\begin{tabular}{lrrrrrrrr}
\toprule
Model & AAPL & AMZN & AVGO & GOOGL & MSFT & NVDA & TSLA & Mean \\
\midrule
Gemini & -0.834 & 0.825 & \textbf{-0.024} & \textbf{0.248} & 0.571 & 0.600 & 0.379 & 0.252 \\
Claude & -0.262 & \textbf{1.051} & -0.094 & 0.165 & 0.335 & 0.826 & 0.473 & \textbf{0.356} \\
GLM-Flash & -0.951 & 0.653 & -0.375 & 0.077 & 0.729 & \textbf{0.867} & 0.578 & 0.226 \\
DeepSeek & -0.320 & -0.001 & -0.296 & 0.126 & 0.146 & 0.486 & 0.812 & 0.136 \\
Kimi & -0.486 & 0.726 & -0.547 & -0.356 & \textbf{1.107} & 0.240 & 0.585 & 0.181 \\
GLM$^\dagger$ & -1.021 & 0.293 & -0.278 & 0.148 & 0.776 & 0.152 & 0.707 & 0.111 \\
GPT-Sol & -0.672 & 0.217 & -0.532 & -0.320 & -0.207 & 0.685 & \textbf{0.927} & 0.014 \\
Doubao & -0.062 & -0.036 & -0.277 & -0.081 & 0.327 & -0.156 & 0.836 & 0.079 \\
MiniMax & -0.142 & 0.714 & -0.738 & -0.288 & 0.105 & -0.117 & 0.505 & 0.005 \\
GPT-Astra & \textbf{0.272} & 0.130 & -0.687 & -0.336 & -0.145 & -0.436 & 0.767 & -0.062 \\
Qwen & -0.875 & -0.068 & -0.427 & -0.761 & -0.136 & 0.203 & 0.275 & -0.256 \\

\bottomrule
\end{tabular}

\caption{\textbf{Annualized Sharpe ratio by stock, 2021--2025.} Mean averages the seven stock-level Sharpe ratios. Bold marks the highest value in each column. $^{\dagger}$ Vision disabled.}

\label{tab:stock_sharpe_results}
\end{table*}

\subsection{Selected Variants and Uncertainty}

\begin{figure*}[tbp]
\centering
\includegraphics[width=\textwidth]{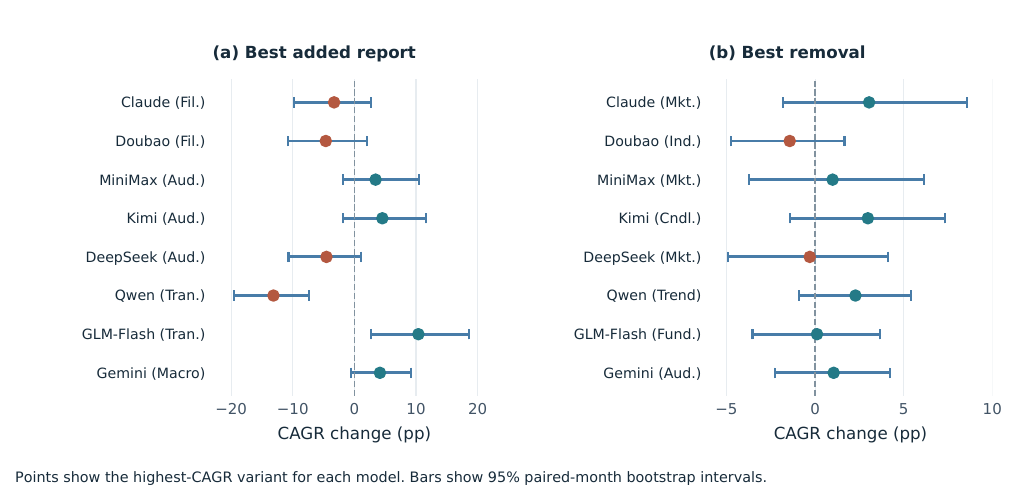}
\caption{\textbf{CAGR change for the highest-return addition and deletion per model.} Bars show 95\% bootstrap intervals. Positive values favor adding the report in (a) or deleting it in (b). Report labels denote filings (Fil.), audio metadata (Aud.), transcripts (Tran.), market data (Mkt.), indicators (Ind.), candlesticks (Cndl.), and fundamentals (Fund.).}
\label{fig:selected_intervals}
\end{figure*}

For each model, Figure~\ref{fig:selected_intervals} shows the added-report and deleted-report variants with the highest CAGR. Tables~\ref{tab:selected_pair} and~\ref{tab:selected_loo} identify the reports and give the control and variant returns.

\begin{table*}[tbp]
\centering
\small
\setlength{\tabcolsep}{4pt}
\begin{tabular}{llrrrrr}
\toprule
Model & Selected report & Control & Variant & Change (pp) & 95\% CI (pp) & Sharpe \\
\midrule
Claude & Filings & 31.90 & 28.61 & -3.29 & [-9.76, +2.69] & 2.742 \\
Doubao & Filings & 13.41 & 8.77 & -4.64 & [-10.78, +1.98] & 0.865 \\
MiniMax & Audio metadata & -1.07 & 2.37 & +3.44 & [-1.91, +10.54] & 0.292 \\
Kimi & Audio metadata & 8.08 & 12.61 & +4.54 & [-1.81, +11.67] & 1.187 \\
DeepSeek & Audio metadata & 51.38 & 46.84 & -4.53 & [-10.69, +1.10] & 3.512 \\
Qwen & Call transcript & 24.27 & 11.14 & -13.13 & [-19.54, -7.36] & 1.303 \\
GLM-Flash & Call transcript & 24.51 & 34.91 & +10.39 & [+2.71, +18.56] & 2.822 \\
Gemini & Macro / policy & 2.80 & 6.94 & +4.15 & [-0.53, +9.19] & 0.678 \\
\bottomrule
\end{tabular}
\caption{Highest-CAGR report addition for each model. Control is the OHLCV-only Market Analyst. Selection covers the ten report types with source data. Control and Variant give CAGR (\%).}
\label{tab:selected_pair}
\end{table*}

\begin{table*}[tbp]
\centering
\small
\setlength{\tabcolsep}{4pt}
\begin{tabular}{llrrrrr}
\toprule
Model & Selected report & Control & Variant & Change (pp) & 95\% CI (pp) & Sharpe \\
\midrule
Claude & Market data & 4.58 & 7.63 & +3.05 & [-1.80, +8.58] & 1.145 \\
Doubao & Technical indicators & 1.13 & -0.30 & -1.43 & [-4.76, +1.66] & 0.014 \\
MiniMax & Market data & 0.03 & 1.02 & +0.99 & [-3.74, +6.13] & 0.187 \\
Kimi & Candlestick & 2.31 & 5.28 & +2.98 & [-1.41, +7.33] & 0.790 \\
DeepSeek & Market data & 2.35 & 2.05 & -0.30 & [-4.93, +4.13] & 0.284 \\
Qwen & Trend image & -2.74 & -0.47 & +2.28 & [-0.91, +5.39] & -0.019 \\
GLM-Flash & Fundamentals & 4.09 & 4.21 & +0.11 & [-3.53, +3.64] & 0.546 \\
Gemini & Audio metadata & 4.65 & 5.70 & +1.05 & [-2.28, +4.22] & 0.632 \\
\bottomrule
\end{tabular}
\caption{Highest-CAGR report deletion for each model. Control is the same model's trading system with all 12 analyst inputs. Positive change favors deletion. Control and Variant give CAGR (\%).}
\label{tab:selected_loo}
\end{table*}

For GPT-Astra, the OHLCV-only Market Analyst earns 4.92\% CAGR. Adding the transcript report yields 4.41\%, a change of $-0.51$ pp (95\% interval $[-3.27,+2.18]$). Removing the trend-image analyst gives the highest CAGR gain among the 12 deletions ($+1.77$ pp, 95\% interval $[-0.68,+4.26]$). All 12 deletion intervals include zero.

\subsection{Agreement Between Report Addition and Retention}

\begin{figure*}[tbp]
\centering
\includegraphics[width=\textwidth]{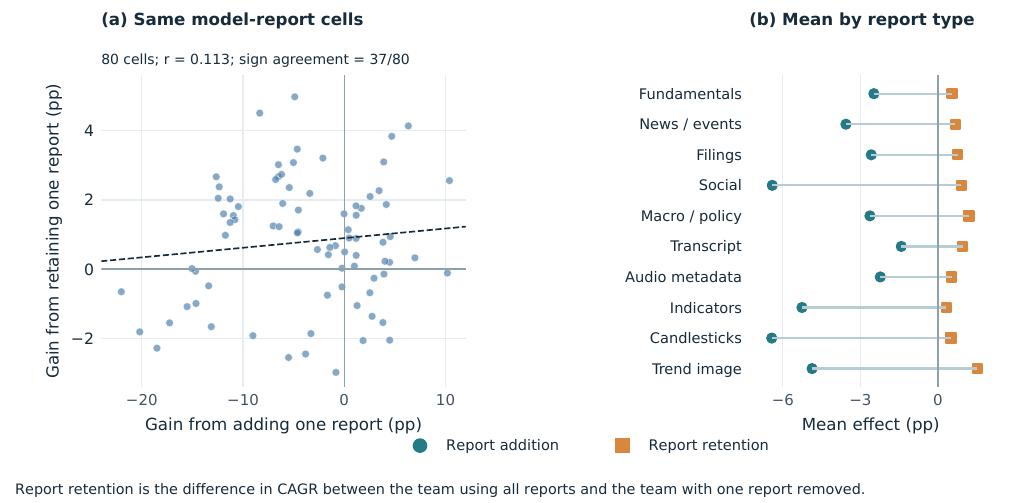}
\caption{\textbf{Report addition versus retention.} Panel (a) plots the two CAGR contrasts for each of 80 model--report pairs. The dashed line shows the linear fit across pairs. Panel (b) gives the means by report type.}
\label{fig:cross_design}
\end{figure*}

Each model--report pair contributes one point to Figure~\ref{fig:cross_design}. The points share models, firms, and months. Across all 80 pairs, Pearson $r=0.113$ and Spearman $\rho=0.030$.

\section{Additional Dataset Diagnostics}
\label{app:dataset_details}

\begin{table*}[tbp]
\centering
\small
\setlength{\tabcolsep}{4pt}
\renewcommand{\arraystretch}{1.06}
\begin{tabularx}{\textwidth}{@{}>{\raggedright\arraybackslash}p{2.35cm}>{\raggedright\arraybackslash}p{3.15cm}Y r@{}}
\toprule
Source or view & Stored inventory, 2015--2025 & Input per stock-month, 2021--2025 & Stock-months (\%) \\
\midrule
Market & 19,362 daily rows & Latest 10 of 120 OHLCV bars in the team Market Analyst's prompt & 420 (100)\\
Fundamentals & 127,907 structured facts & 120 facts selected by filing date, median 117 complete facts in the prompt (114--120) & 420 (100)\\
News/events & 64,127 titles & Median 40 headlines (0--40) & 418 (99.5)\\
\quad With summary & 2,632 of the titles (4.1\%) & Median 0 complete summaries (0--33) & 58 (13.8)\\
Social & 43,193 stories/comments & Median 7 daily sentiment aggregates (2--80) & 420 (100)\\
Macro/policy & 17 series plus policy documents & 17 series values and 4 policy excerpts & 420 (100)\\
Filings & 744 documents & 6 filing excerpts & 420 (100)\\
Call transcripts & 307 files & 2 call excerpts & 420 (100)\\
Call audio & 168 recordings (159.68 hours) & Metadata for 4 recordings, including duration and quality & 420 (100)\\
\midrule
Indicators & Derived from market data & Indicators computed from price history & 420 (100)\\
Price charts & Derived from market data & Candlestick and trend images & 420 (100)\\
\bottomrule
\end{tabularx}
\caption{\textbf{Stored sources and inputs available per decision.} The final column counts stock-months with at least one item of the indicated kind and gives the percentage of all 420 stock-months. We checked the prompts and chart files from the vision-enabled Claude replay. Parentheses in the input column give the observed range. Audio availability refers to recording metadata.}
\label{tab:source_modalities}
\end{table*}

\begin{figure*}[tbp]
\centering
\includegraphics[width=\textwidth]{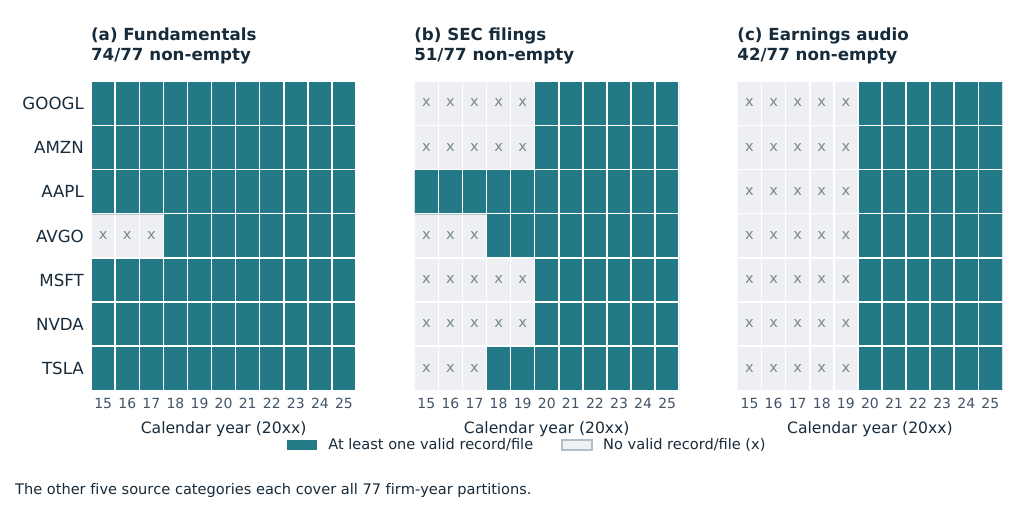}
\caption{\textbf{Firm-level localization of missing inventory.} Filled cells contain at least one valid record or file; crosses mark empty partitions.}
\label{fig:firm_year_gaps}
\end{figure*}

\subsection{Firm--Year Coverage}

Figure~\ref{fig:firm_year_gaps} resolves the three incomplete source categories by firm and year. Fundamentals are missing for Broadcom in 2015--2017. Filings are available for Apple throughout, for Broadcom and Tesla from 2018, and for the remaining firms from 2020. Audio is available from 2020 for all seven firms. The remaining five source categories have non-empty coverage in all 77 firm--year partitions, subject to the content-depth and sampling qualifications in Section~\ref{sec:dataset_construction}.

\begin{figure*}[tbp]
\centering
\includegraphics[width=\textwidth]{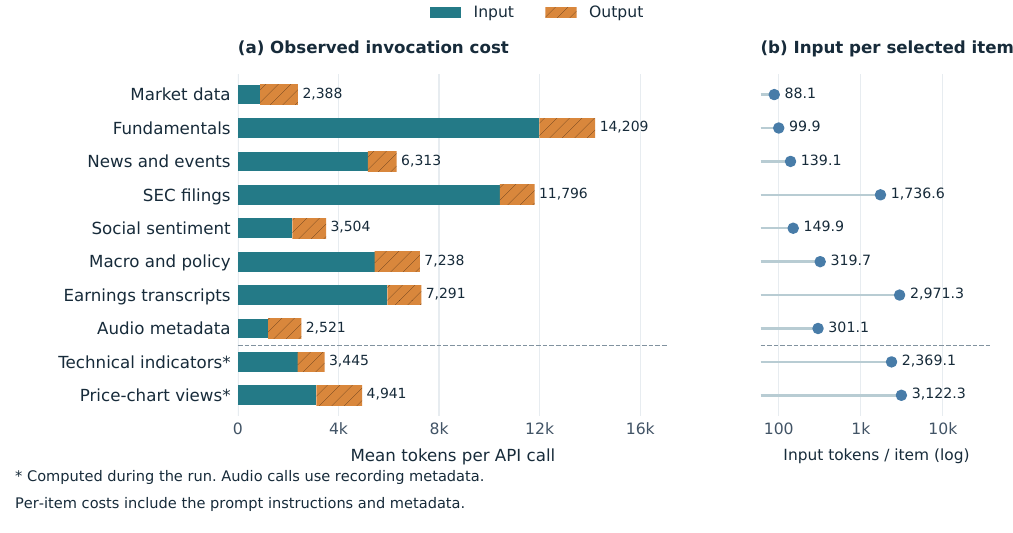}
\caption{\textbf{Token usage by source and derived view.} (a) Mean input and output tokens per API call. (b) Aggregate input tokens divided by the number of selected records serialized into prompts, on a logarithmic axis. Stars denote runtime-derived views. Audio costs are for metadata-only calls. Counts include retries.}
\label{fig:token_costs}
\end{figure*}

\subsection{Observed Token Costs}
\label{app:token_costs}

The token logs cover 11 models, seven stocks, and 60 month-end decisions per stock over 2021--2025. Figure~\ref{fig:token_costs} and Table~\ref{tab:dataset_token_accounting} summarize the provider-reported token statistics. Calls with recorded token usage include retries. For source category $m$, the input cost per selected item is
\begin{equation}
C_m^{\mathrm{item}}=
\frac{\sum_{k\in\mathcal{K}_m} I_k}
{\sum_{k\in\mathcal{K}_m} R_k},
\end{equation}

where $I_k$ is the recorded input-token count and $R_k$ is the number of selected records serialized into invocation $k$. Fixed instructions and metadata are included.

Fundamentals and filings have the largest mean invocation costs (14,208.7 and 11,795.8 total tokens), while transcripts have the largest input cost per selected source record among the persisted categories (2,971.3 tokens). The ten source and derived-view categories account for 312.45 million of the 575.76 million tokens used by the trading system.

The audio cost covers metadata such as recording duration and quality. The price-chart category combines candlestick and trend-image calls.

\begin{table*}[tbp]
\centering
\small
\setlength{\tabcolsep}{4pt}
\begin{tabular}{lrrrrrr}
\toprule
Source / view & Calls & Input/call & Output/call & Total/call & Items/call & Input/item\\
\midrule
Market data & 4,620 & 881.4 & 1,506.6 & 2,388.0 & 10.0 & 88.1\\
Fundamentals & 4,620 & 11,985.6 & 2,223.2 & 14,208.7 & 120.0 & 99.9\\
News and events & 4,583 & 5,170.6 & 1,142.7 & 6,313.3 & 37.2 & 139.1\\
SEC filings & 4,618 & 10,419.3 & 1,376.4 & 11,795.8 & 6.0 & 1,736.6\\
Social sentiment & 4,620 & 2,163.2 & 1,340.5 & 3,503.6 & 14.4 & 149.9\\
Macro and policy & 4,620 & 5,434.2 & 1,803.6 & 7,237.8 & 17.0 & 319.7\\
Earnings transcripts & 4,619 & 5,942.5 & 1,348.7 & 7,291.3 & 2.0 & 2,971.3\\
Audio metadata & 4,620 & 1,204.5 & 1,316.2 & 2,520.7 & 4.0 & 301.1\\
Technical indicators & 4,620 & 2,369.1 & 1,075.8 & 3,444.9 & 1.0 & 2,369.1\\
Price-chart views & 8,400 & 3,122.3 & 1,818.4 & 4,940.7 & 1.0 & 3,122.3\\
\bottomrule
\end{tabular}
\caption{Token usage in the trading system. The per-call columns give means across calls with recorded usage. Input/item divides total input tokens by the total number of items in those calls.}
\label{tab:dataset_token_accounting}
\end{table*}

\FloatBarrier

\section{Transaction Costs}
\label{app:transaction_costs}
For position $q_{i,d}$ and one-way cost rate $c$, we subtract $c\sum_i|q_{i,d}-q_{i,d-1}|/7$ from the daily portfolio return before compounding. We start flat and charge final liquidation. Reversing a position trades two units of exposure. The fee model charges only changes in target exposure. The continuously invested equal-weight portfolio therefore incurs costs only at entry and liquidation. Turnover to restore equal weights after prices move is excluded. We set borrow fees, slippage, and price impact to zero.

\begin{table}[htbp]
\centering
\small
\setlength{\tabcolsep}{4pt}
\begin{tabular}{@{}lrrrr@{}}
\toprule
Strategy & 0 bp & 5 bp & 10 bp & 20 bp \\
\midrule
Gemini & 4.65 & 3.71 & 2.78 & 0.94 \\
Claude & 4.58 & 4.07 & 3.57 & 2.57 \\
GLM-Flash & 4.09 & 3.30 & 2.51 & 0.95 \\
DeepSeek & 2.35 & 1.72 & 1.10 & -0.13 \\
Kimi & 2.31 & 1.61 & 0.92 & -0.44 \\
GLM$^{\dagger}$ & 2.15 & 1.40 & 0.65 & -0.83 \\
GPT-Sol & 1.81 & 1.44 & 1.08 & 0.35 \\
Doubao & 1.13 & 0.62 & 0.12 & -0.89 \\
MiniMax & 0.03 & -0.42 & -0.86 & -1.75 \\
GPT-Astra & -0.05 & -0.55 & -1.05 & -2.04 \\
Qwen & -2.74 & -3.18 & -3.62 & -4.48 \\
\midrule
Window long & 3.56 & 2.34 & 1.14 & -1.23 \\
Momentum (20d) & 6.73 & 5.47 & 4.23 & 1.78 \\
Reversal (20d) & -7.52 & -8.61 & -9.69 & -11.81 \\
\midrule
Daily equal-weight & 33.29 & 33.27 & 33.24 & 33.19 \\
\bottomrule
\end{tabular}
\caption{Net portfolio CAGR (\%) at four one-way transaction cost rates. Each strategy uses the same positions at all four rates. Momentum and reversal use a prespecified 20-day lookback. $^{\dagger}$ Vision disabled.}
\label{tab:net_cagr}
\end{table}

\section{Downstream Decision Consistency}
\label{app:decision_consistency}

All 1,155 decisions received three votes. The numbers with zero, one, two, and three votes matching the original action were 127, 222, 358, and 448, respectively. Table~\ref{tab:downstream_consistency} groups these decisions by the model that produced the archived action.

\begin{table}[htbp]
\centering
\small
\setlength{\tabcolsep}{4pt}
\begin{tabular}{@{}lrrr@{}}
\toprule
Model & Reproduced & Flagged & Flagged (\%) \\
\midrule
MiniMax   & 67 & 38 & 36.2 \\
Claude    & 89 & 16 & 15.2 \\
DeepSeek  & 70 & 35 & 33.3 \\
Doubao    & 73 & 32 & 30.5 \\
Gemini    & 66 & 39 & 37.1 \\
GLM       & 62 & 43 & 41.0 \\
GLM-Flash & 77 & 28 & 26.7 \\
GPT-Sol   & 75 & 30 & 28.6 \\
GPT-Astra & 80 & 25 & 23.8 \\
Kimi      & 69 & 36 & 34.3 \\
Qwen      & 78 & 27 & 25.7 \\
\midrule
All models & 806 & 349 & 30.2 \\
\bottomrule
\end{tabular}
\caption{Cross-model screening of final team actions. At least two
matching votes reproduce an action. Each model contributes 105 cases.}
\label{tab:downstream_consistency}
\end{table}

\section{Frozen-Report Reruns}
\label{app:frozen_reports}

Table~\ref{tab:frozen_repeats} compares the three reruns with the original condition D in Table~\ref{tab:frozen_conditions}. All four runs use the same reports and team settings for each model.

\begin{table}[!htbp]
\centering
\footnotesize
\setlength{\tabcolsep}{2.1pt}
\begin{tabular}{@{}lrrrrrr@{}}
\toprule
& \multicolumn{3}{c}{D CAGR (\%)} & \multicolumn{3}{c}{Change from D (pp)} \\
\cmidrule(lr){2-4}\cmidrule(l){5-7}
Model & 1 & 2 & 3 & $\Delta_1$ & $\Delta_2$ & $\Delta_3$ \\
\midrule
Claude & 4.78 & 4.64 & 4.72 & $+0.05$ & $-0.09$ & $-0.01$ \\
Doubao & 1.32 & 1.29 & 1.25 & $+0.04$ & $+0.01$ & $-0.03$ \\
MiniMax & 0.27 & 0.03 & $-0.03$ & $+0.11$ & $-0.13$ & $-0.19$ \\
Kimi & 2.28 & 2.63 & 2.92 & $-0.36$ & $-0.01$ & $+0.28$ \\
DeepSeek & 3.13 & 3.18 & 3.05 & $-0.04$ & $+0.01$ & $-0.12$ \\
Qwen & $-2.23$ & $-2.47$ & $-2.15$ & $-0.05$ & $-0.29$ & $+0.03$ \\
GLM-Flash & 4.39 & 4.25 & 4.49 & $+0.03$ & $-0.11$ & $+0.13$ \\
Gemini & 4.93 & 4.77 & 5.03 & $+0.05$ & $-0.11$ & $+0.15$ \\
GPT-Astra & 0.14 & $-0.03$ & $-0.12$ & $+0.06$ & $-0.11$ & $-0.20$ \\
GPT-Sol & 2.22 & 1.92 & 1.86 & $+0.26$ & $-0.04$ & $-0.10$ \\
\bottomrule
\end{tabular}
\caption{Condition D reruns. Columns 1--3 give CAGR for each run. Each $\Delta_j$ is run $j$'s CAGR minus the original D in Table~\ref{tab:frozen_conditions}.}
\label{tab:frozen_repeats}
\end{table}

\end{document}